\documentclass[twoside,twocolumn,9pt]{article}
\usepackage{extsizes}
\usepackage[super,sort&compress,comma]{natbib} 
\usepackage[version=3]{mhchem}
\usepackage[left=1.5cm, right=1.5cm, top=1.785cm, bottom=2.0cm]{geometry}

\usepackage{balance}
\usepackage{mathptmx}
\usepackage{sectsty}
\usepackage{graphicx} 
\usepackage{lastpage}
\usepackage[format=plain,justification=justified,singlelinecheck=false,font={stretch=1.125,small,sf},labelfont=bf,labelsep=space]{caption}
\usepackage{float}
\usepackage{fancyhdr}
\usepackage{fnpos}
\usepackage[english]{babel}
\usepackage{siunitx}
\addto{\captionsenglish}{%
  \renewcommand{\refname}{Notes and references}
}
\usepackage{array}
\usepackage{droidsans}
\usepackage{charter}
\usepackage[T1]{fontenc}
\usepackage[usenames,dvipsnames]{xcolor}
\usepackage{setspace}
\usepackage[compact]{titlesec}
\usepackage{hyperref}
\usepackage{caption}

\usepackage{epstopdf}

\definecolor{cream}{RGB}{222,217,201}

\begin{document}

\pagestyle{fancy}
\thispagestyle{plain}
\fancypagestyle{plain}{
\renewcommand{\headrulewidth}{0pt}
}

\makeFNbottom
\makeatletter
\renewcommand\LARGE{\@setfontsize\LARGE{15pt}{17}}
\renewcommand\Large{\@setfontsize\Large{12pt}{14}}
\renewcommand\large{\@setfontsize\large{10pt}{12}}
\renewcommand\footnotesize{\@setfontsize\footnotesize{7pt}{10}}
\makeatother

\renewcommand{\thefootnote}{\fnsymbol{footnote}}
\renewcommand\footnoterule{\vspace*{1pt}%
\color{cream}\hrule width 3.5in height 0.4pt \color{black}\vspace*{5pt}} 
\setcounter{secnumdepth}{5}

\makeatletter 
\renewcommand\@biblabel[1]{#1}            
\renewcommand\@makefntext[1]%
{\noindent\makebox[0pt][r]{\@thefnmark\,}#1}
\makeatother 
\renewcommand{\figurename}{\small{Fig.}~}
\sectionfont{\sffamily\Large}
\subsectionfont{\normalsize}
\subsubsectionfont{\bf}
\setstretch{1.125} 
\setlength{\skip\footins}{0.8cm}
\setlength{\footnotesep}{0.25cm}
\setlength{\jot}{10pt}
\titlespacing*{\section}{0pt}{4pt}{4pt}
\titlespacing*{\subsection}{0pt}{15pt}{1pt}

\fancyfoot{}
\fancyfoot[RO]{\footnotesize{\sffamily{1--\pageref{LastPage} ~\textbar  \hspace{2pt}\thepage}}}
\fancyfoot[LE]{\footnotesize{\sffamily{\thepage~\textbar\hspace{3.45cm} 1--\pageref{LastPage}}}}
\fancyhead{}
\renewcommand{\headrulewidth}{0pt} 
\renewcommand{\footrulewidth}{0pt}
\setlength{\arrayrulewidth}{1pt}
\setlength{\columnsep}{6.5mm}
\setlength\bibsep{1pt}

\makeatletter 
\newlength{\figrulesep} 
\setlength{\figrulesep}{0.5\textfloatsep} 

\newcommand{\topfigrule}{\vspace*{-1pt}%
\noindent{\color{cream}\rule[-\figrulesep]{\columnwidth}{1.5pt}} }

\newcommand{\botfigrule}{\vspace*{-2pt}%
\noindent{\color{cream}\rule[\figrulesep]{\columnwidth}{1.5pt}} }

\newcommand{\dblfigrule}{\vspace*{-1pt}%
\noindent{\color{cream}\rule[-\figrulesep]{\textwidth}{1.5pt}} }

\makeatother

\twocolumn[
  \begin{@twocolumnfalse}
\vspace{1em}
\sffamily
\begin{tabular}{m{0.0cm} p{17.5cm}}

 & \noindent\LARGE{\textbf{Fabrication of ultra-small magnetic tunnel junctions enabled by electrodeposition}}\\

\vspace{0.3cm} & \vspace{0.3cm} \\

 & \noindent\large{Nuno Caçoilo$^{\ast}$\textit{$^{a}$}, Laurent Cagnon\textit{$^{b}$}, Ricardo Sousa\textit{$^{a}$}, Olivier Fruchart\textit{$^{a}$} and Ioan-Lucian Prejbeanu$^{\dagger}$\textit{$^{a}$}}\\

\vspace{0.3cm} & \vspace{0.3cm} \\

 & \noindent\normalsize{Electrodeposition offers a versatile route to fabricate nanostructures with a broad range of materials and shapes.} Here, we integrate electrodeposition directly into the magnetic tunnel junction fabrication process by filling electron-beam defined nano-vias. These deposited structures display a large vertical aspect-ratio and are used as a hard mask that defines the device, allowing for a lateral size scaling to below \SI{20}{\nano\meter} without the need for an aggressive lateral trimming. The resulting magnetoresistive devices reach electrical diameters below \SI{10}{\nano\meter}, with some offering tunnel magnetoresistance values above \SI{100}{\percent}. Current-control of the magnetisation by spin-transfer torque is demonstrated in devices with larger diameter. These results demonstrate that an electrochemical step can be implemented directly into a magnetic tunnel junction process flow. This proof of concept opens a possible route to the electrodeposition of magnetic and/or non-magnetic layers within future nano-devices and 3D spintronic architectures.\end{tabular}

 \end{@twocolumnfalse} \vspace{0.6cm}
 
]

\renewcommand*\rmdefault{bch}\normalfont\upshape
\rmfamily
\section*{}
\vspace{-1cm}


\footnotetext{\textit{$^{a}$Univ. Grenoble Alpes, CNRS, Grenoble INP, SPINTEC, 38000 Grenoble, France}}
\footnotetext{\textit{$^{b}$Univ. Grenoble Alpes, CNRS, Institut Néel, F-38042 Grenoble, France}}
\footnotetext{\textit{$^{\ast}$ nunocacoilo@gmail.com and $^{\dag}$ ioan-lucian.prejbeanu@cea.fr}}

\section{Introduction}
The Magnetic Random-Access Memory combines non-volatility with very large write endurance and high speed operation \cite{dieny_opportunities_2020}. Its main building block, the magnetic tunnel junction (MTJ), is composed (in its simplest implementation) of two ferromagnets (CoFeB) spaced by a thin insulating layer (MgO). Usually the magnetisation of one of these layers can be controlled (storage layer) using an external stimulus, while the other one remains pinned (reference layer). The relative orientation between their magnetisations can be detected electrically through the change in the measured resistance. In spin-transfer torque MTJ (STT-MTJ), the magnetic state of the storage layer can be reversed by passing a current through the junction with the appropriate current polarity. These properties give us a device with a magnetic state that can be read and controlled electrically, without the need for magnetic fields. 
\begin{figure}[h!]
\centering
  \includegraphics[scale=1]{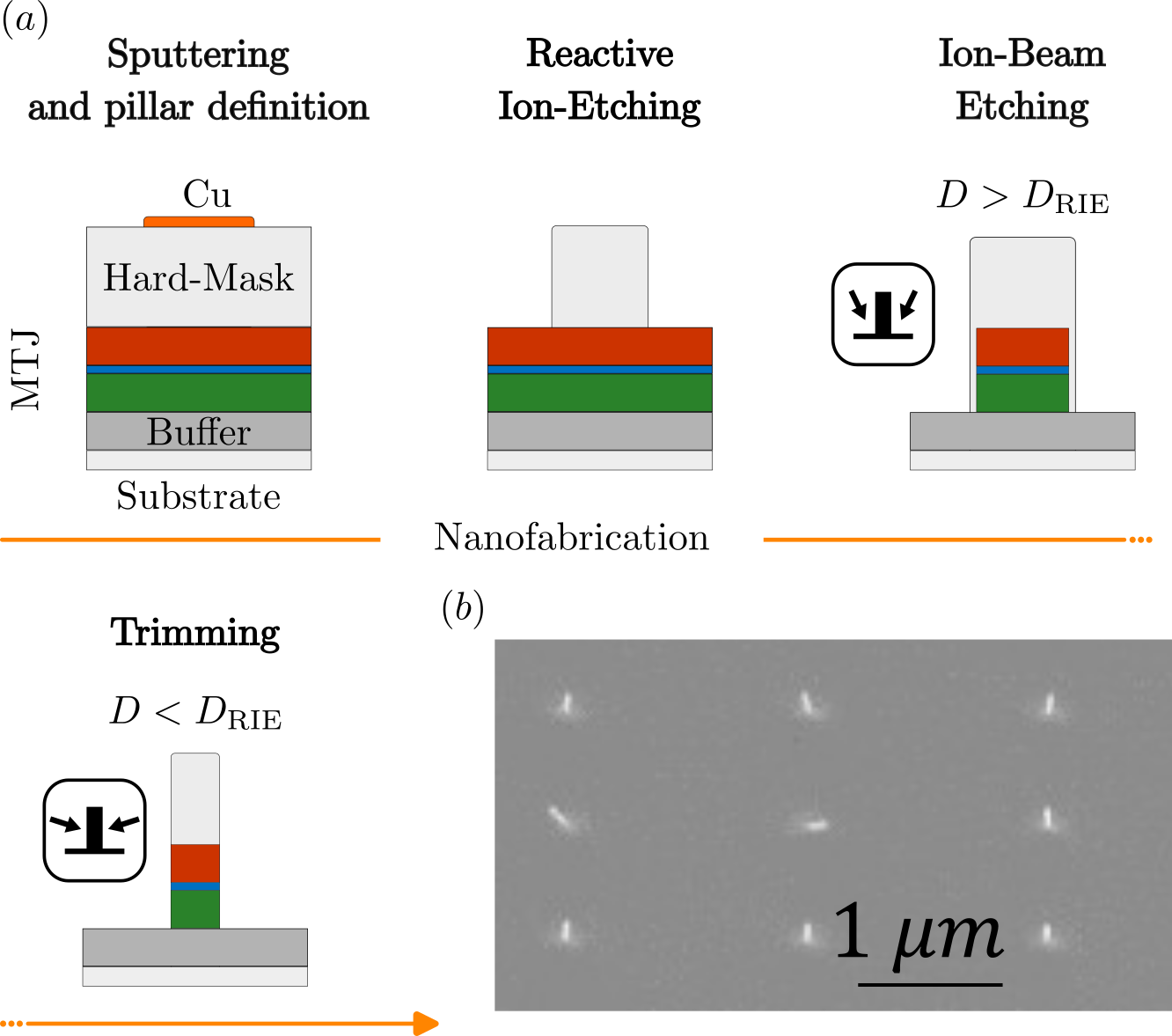}
  \caption{($a$) Process flow of a magnetic tunnel junction using extreme lateral trimming to achieve ultra-small dimensions and ($b$) scanning electron microscopy image of several pillars after aggressive etching.}
  \label{figure:figure1}
\end{figure} 
Moreover, it offers non-volatility: a magnetic state stable against thermal fluctuations, the storage layer retaining its information for a certain time depending on the magnitude of the energy barrier separating the two magnetic configurations. This barrier is calculated by the product of the magnetic volume and an effective magnetic anisotropy, which results from the competition between a geometry dependent shape anisotropy, and the perpendicular magnetic anisotropy originating at the CoFeB/MgO interface. To increase array density and lower the writing current, it is necessary to reduce the device lateral dimension. However, this brings a reduced magnetic volume and limits the energy barrier, and therefore a lower device stability.

Thus, maintaining a large enough stability for memory applications becomes challenging below around \SI{20}{\nano\meter} \cite{sato_properties_2014}.
In recent years, great efforts have been put in to increase this stability in such small dimensions\cite{cacoilo_towards_2026}. These include high vertical aspect-ratio storage layers \cite{watanabe_shape_2018, perrissin_highly_2018}, multiple CoFeB/MgO interfaces \cite{nishioka_novel_2019, jinnai_high-performance_2020, jinnai_fast_2021} and additional sources of perpendicular magnetic anisotropy \cite{lyu_l10_2024, n_cacoilo_dipole-coupled_2024}. A second challenge concerns nanofabrication at these extreme dimensions, as it is highly dependent on the reliable definition of narrow pillars. To illustrate this, we showcase a typical MTJ fabrication in Figure \ref{figure:figure1} (\textit{a)}. After sputtering the full stack (that includes the MTJ), electron-beam lithography (EBL) is conducted and Cu is deposited to define the shape of the pillar. The hard-mask is etched by reactive-ion etching, in principle retaining the shape and dimensions ($D_\textrm{RIE}$) provided from the lithography. Afterward, this pillar shape is transferred to the MTJ using ion-beam etching. Usually, this step can slightly increase the diameter of the pillar (\textit{D}) due to redeposits. A light trimming at a grazing angle can be done to remove these, reducing the pillar size and lowering the possibility of shunts across the tunnel barrier. To scale the device to extreme lateral dimensions, the duration of this trimming step can be increased \cite{perrissin_highly_2018, cacoilo_towards_2026}. However, excessive trimming can erode the MTJ sidewalls faster than the hard mask, leading to tilted or fallen pillars \cite{perrissin_perpendicular_2019} [as shown in the scanning electron microscopy image of Figure \ref{figure:figure1} (\textit{b})]. Other approaches that use thinner hard-masks to reduce the total aspect-ratio of the device or pre-patterned Ta-posts can mitigate these limitations to some extent \cite{nguyen_novel_2017, wan_fabrication_2022}.  

We consider electrodeposition (ECD) as a different approach to define our devices. Since the growth occurs only on a conductive surface, electrodeposition can be confined within nano-vias in an insulating matrix over a conductive layer. This highly reliable and reproducible filling is at the backbone of back-end-of-line interconnects, scalable to lateral dimensions approaching \SI{10}{\nano\meter} \cite{van_der_veen_damascene_2018}. Additionally, this technique provides access to a broad range of magnetic and non-magnetic materials, making it attractive not only as a method for forming 3D conductive nanostructures, but also as a potential integration platform for scaled spintronic devices. In this context, early work combined lithography with techniques including electrodeposition for the fabrication of arrays of magnetic pillars, motivated by high density patterned magnetic recording media \cite{chou_nanolithographically_1996, savas_properties_1999, farhoud_fabrication_1999, martin_ordered_2003}. Electrodeposition has also been used for the fabrication of nanostructures that exhibit spin-dependent transport. For instance, Giant-magnetoresistance (GMR) was demonstrated in grown Co/Cu and NiFe/Cu multilayered nanowires \cite{blondel_giant_1994, liu_perpendicular_1995} and tunnel magnetoresistance was observed in Ni/NiO/Co nanowires \cite{sokolov_-situ_2011, tsymbal_resonant_2003}. More recently, electrodeposition has been used to define flux concentrators of hundreds of microns in size that enhance the sensitivity of independently fabricated magnetoresistive sensors \cite{manceau_large_2023}. However, electrodeposition has not yet been directly integrated in the fabrication of a functional MgO-based MTJs. It is then necessary to understand if a patterned MTJ device retains its magnetic and electrical properties after exposure to an electrolyte and the potentials applied during electrodeposition. Additionally, it remains to be confirmed if the deposited material can survive ion-beam etching at this small scale and support further electrical connection. Thus, as a first proof-of-concept, we electrodeposit Pt within nano-vias defined by electron-beam lithography and use the resulting deposit to define MTJs with dimensions below \SI{20}{\nano\meter}. The fabricated devices show large tunnel magnetoresistance (TMR) and spin-transfer torque (STT) switching, demonstrating that electrodeposition can be incorporated directly into the MTJ nanofabrication, while retaining its essential transport properties. Beyond the hard-mask proof of concept shown here, this work opens new possibilities towards the direct integration of electrodeposited materials, both non-magnetic and magnetic, in spintronic architectures embedding MTJs. 

\section{Results and Discussion}
\subsection*{Preparation of a Pt Electrolyte bath}
\begin{figure}[ht]
\centering
  \includegraphics[scale = 1]{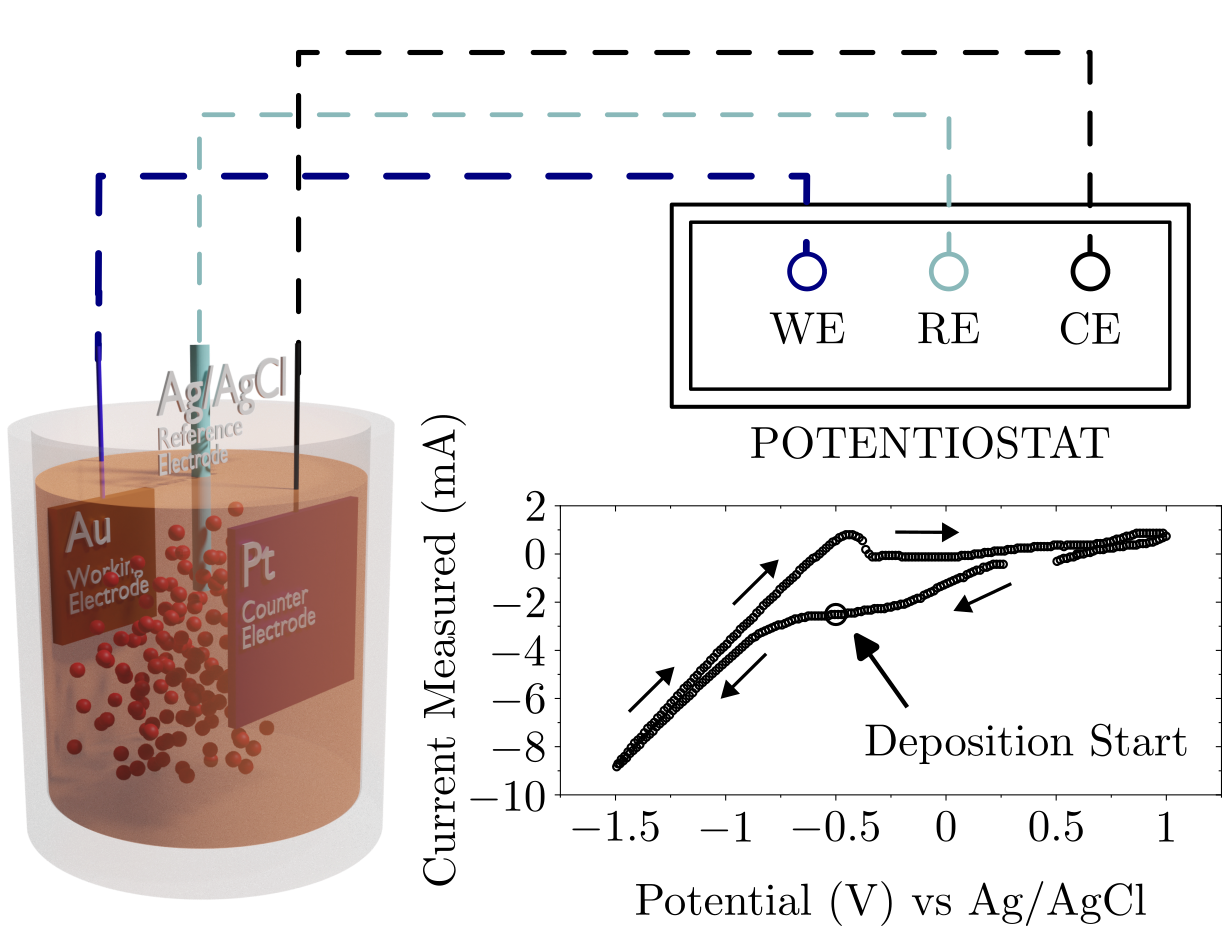}
  \caption{Three-electrode cell  where an Au working electrode, Pt counter electrode and Ag/AgCl reference electrode are immersed in the electrolyte (orange solution, with free ions represented as red spheres) and associated cyclic voltammogram of the Pt electrolyte.}
  \label{figure:figure2}
\end{figure}
\begin{figure*}[!t]
  \includegraphics[scale = 1]{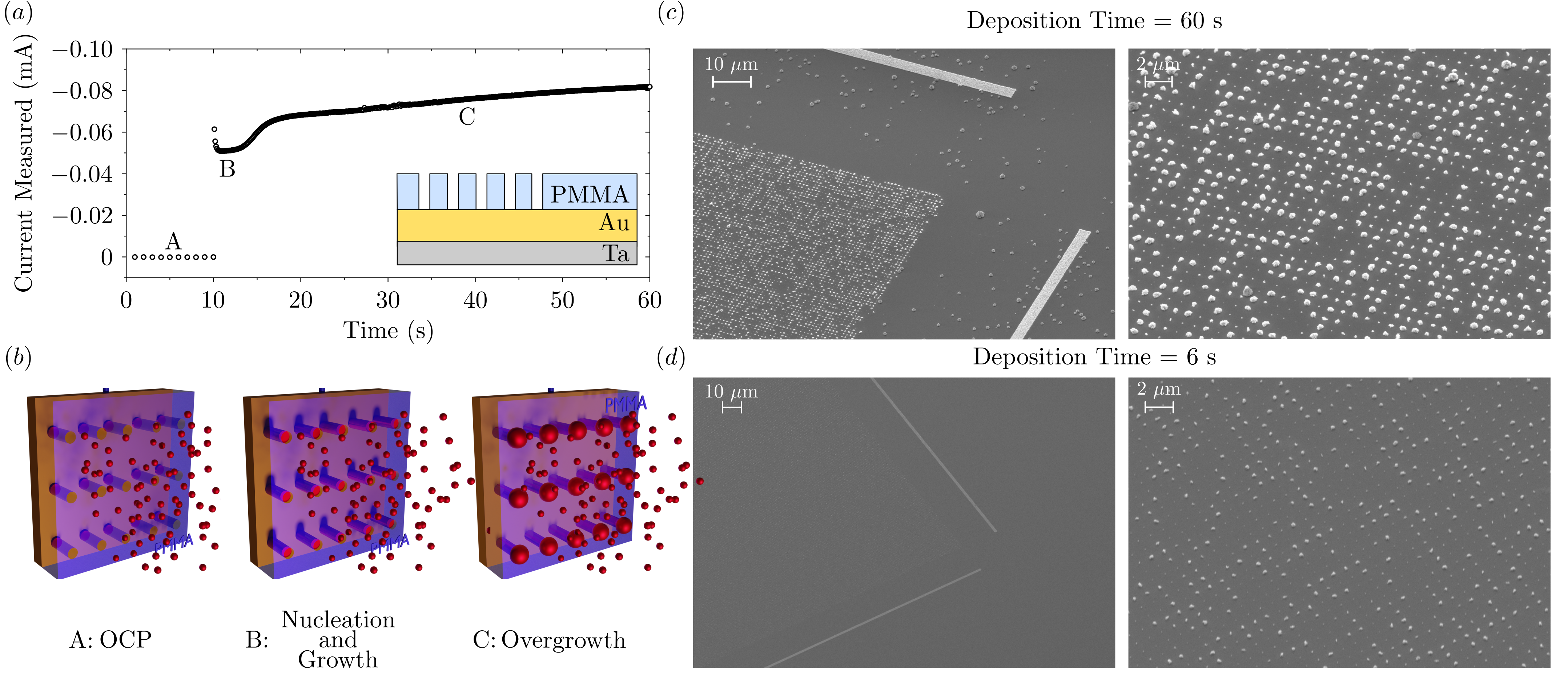}
  \caption{(\textit{a}) Measured current as a function of the deposition time for a Pt electrolyte at an applied voltage of \SI{- 0.55}{\volt} and (\textit{b}) associated diagram of the open circuit, followed by nucleation and growth, and overgrowth. Scanning electron images of patterned arrays for a (\textit{c}) \SI{60}{\second} and (\textit{d}) \SI{6}{\second} electrodeposition time after a \SI{10}{\second} OCP step.}
  \label{figure:figure3}
\end{figure*}
For this demonstration, we use a Pt electrolytic bath consisting of {[3.3 g/L K$_2$PtCl$_6$ + 40 g/L H$_3$BO$_3$]} \cite{jyoko_preparation_1999}. A potentiostatic approach is used to deposit the metal through a three-electrode setup \cite{allongue_self-ordered_2006}, shown in the schematics of Figure \ref{figure:figure2}. The three electrodes are placed inside the same electrolyte. The working electrode, WE, is typically made of a noble metal, such as Au, Cu, or Ag. In this initial approach, we use a bilayer of Ta (\SI{15}{\nano\meter}) | Au (\SI{100}{\nano\meter}) prepared by physical vapour deposition. The counter electrode, CE, enables the current to flow in the circuit and, in this situation, is made of Pt. The reference electrode, RE, is placed between the WE and the CE and is used to measure the potential applied to the WE. Because the RE is an unpolarized electrode, here we use a saturated Ag/AgCl electrode. To study the electrochemical behaviour of the electrolyte bath, we use cyclic voltammetry (CV), in which we vary the voltage while measuring the current. This procedure allows us to identify the specific reactions that occur at the WE interface\cite{allongue_self-ordered_2006}.  

In Figure \ref{figure:figure2} the CV of this electrolyte is shown, whose potential is measured against Ag/AgCl RE. The scan starts at the open circuit potential (OCP), in which there is no net current in the system (the cathodic current is the same as the anodic current). Then the voltage is swept to more negative values, increasing the contribution of the cathodic current. Platinum begins to deposit around \SI{-0.4}{\volt} following \cite{chu_fabrication_2004}
\begin{equation*}
    \textrm{PtCl}_6^{2-} + 2e^- \rightarrow \textrm{PtCl}_4^{2-} + 2\textrm{Cl}^{-} 
\end{equation*}
\begin{equation*}
    \textrm{PtCl}_4^{2-} + 2e^- \rightarrow \textrm{Pt} + 4\textrm{Cl}^-.
\end{equation*}
In the reverse scan, a peak appears around the same cathodic region, often associated with hydrogen evolution \cite{gabe_role_1997}. As the potential is swept towards the anodic region, no clear Pt dissolution peak is observed within the investigated potential window.

\subsection*{Optimisation of the nano-vias in PMMA}
After identifying the potential at which Pt is deposited, we move to its deposition inside pre-patterned nano-vias. The patterning is done using electron-beam lithography (EBL) to define trenches and nano-vias with different critical dimensions (CD) in an electron-sensitive positive resist Poly(methyl methacrylate) (PMMA). No oxygen plasma cleaning is done after development to avoid widening the defined vias. Here, in contrast to the conventional situation of filling vias, such as interconnects (using a damascene process), we use a conductive underlayer as a WE, so that the deposit can be directly used as a pillar, without the need for chemical mechanical polishing. The initial filling trials are carried out using the Ta $\vert$ Au bilayer, commonly used for nanowire deposition in the pores of polycarbonate or alumina templates\cite{stano_magnetic_2018, fernandez-gonzalez_scaling_2021}. After resist development, we expect the via height to be the same thickness as the spin-coated PMMA. This parameter is crucial: as the deposited metal is to be used as a hard mask, it needs to remain thick enough after ion-milling to be further connected electrically. However, it should not be so tall that the pillar becomes tilted or collapses because of its high aspect-ratio. Thus, it is necessary to be able to control the thickness of the PMMA layer to accommodate for a certain range of metallic deposit inside the nano-via (Supplementary Information). For an initial trial, we use a PMMA thickness of \SI{70}{\nano\meter}. Using the same Pt electrolyte as before, we start with a \SI{10}{\second} OCP measurement and step the applied potential to \SI{-0.55}{\volt}. The application of this potential can be associated with the steep increase of the cathodic current, as observed in the dependence of the measured current as a function of time in Figure \ref{figure:figure3} ($a$). Moreover, after a short drop, there is a near constant current value which corresponds to the filling of the patterned structures. At around \SI{13}{\second}, we see an increase of the magnitude of absolute current, indicative of a larger contact area. This can be because of a non-uniform growth along the patterns (possible because of remains of PMMA at the bottom of the lithography patterns) and most likely, associated with overgrowth (the commonly observed mushroom shape). The proposed evolution in time of the shape of the structures follows the schematics of Figure \ref{figure:figure3} ($b$). By scanning electron microscopy, we see the case for the deposition of the structures for two different deposition times of 60 and \SI{6}{\second}, both after a \SI{10}{\second} OCP and without the stripping of PMMA [respectively, Figure \ref{figure:figure3} (\textit{c}) and (\textit{d})]. In both situations, it is observed that the rectangular trenches are filled, even if there might have been some PMMA residues after development (Supplementary Information). For the case of \SI{60}{\second} electrodeposition, there is a clear overfilling of the structures. This is non-uniform throughout the array, which points to a non-uniform nucleation of the deposit. Even if the extent of the overgrowth of different nano-vias is clearly different, it should be noted that the overgrowth speed is faster than the growth inside the nano-via itself, related to the larger conductive area. Thus, even if the growth inside the via was mostly uniform, the first structures overgrowing will do so faster. We may then expect a certain degree of deposition in most of the vias, if there is enough time for nucleation. The same situation, although not so extreme, is also observed with the smaller electrodeposition time scale of \SI{6}{\second}. These initial trials show that we can fill nano-vias defined by EBL from the bottom exposed conductive layer.

\subsection*{Integration of Pt electrodeposition into an MTJ fabrication}
We now move to the direct integration of electrodeposition on a functional perpendicular MTJ stack. We use a 2-inch wafer with a stack structure composed of, from bottom to top: the buffer layers [Ta (220) | FeCo(B) (8) | Pt (80)], the magnetic tunnel junction [$\{$Co (5) / Pt (2.5)$\}_{\times 6}$ | Co (5) | Ru (9) | $\{$Co (5) / Pt (2.5)$\}_{\times 3}$ | Co (5) | W (2) | FeCo(B) (10) | Mg (7.5) | oxidation | Mg (5.0) | FeCo(B) (5) ] and the capping layers [W (2) | Ta (20) | Pt (50)] (nominal thicknesses in Angstroms). The reference layer $\{\textrm{Co/Pt}$\}$_{\times 3}$ | Co | W | FeCo(B) is antiferromagnetically coupled through the Ru layer to the [$\{\textrm{Co/Pt}$\}$_{\times 6}$ | Co] multilayer. The thicknesses and number of laminations of these different layers were optimised to ensure sufficiently large stability and low stray field from the reference layer. The tunnel barrier is formed by natural oxidation for \SI{30}{\second} at a pressure of $3\times10^{-2}$ mbar and has a measured blanket film resistance $\cdot$ area product ($R\cdot A$) of $5.1\pm\SI{0.3}{\ohm\micro\meter\squared}$. The capping layers are intended to provide a conductive surface for further electrodeposition. The stack is annealed at \SI{300}{\degreeCelsius} for \SI{10}{\minute} prior to PMMA spin-coating. Finally, to reduce the risk of overgrowth, we increase the thickness of the PMMA from \SI{70}{\nano\meter} to \SI{220}{\nano\meter} (Supplementary Information).
\begin{figure}[h!]
\centering
  \includegraphics[scale=1]{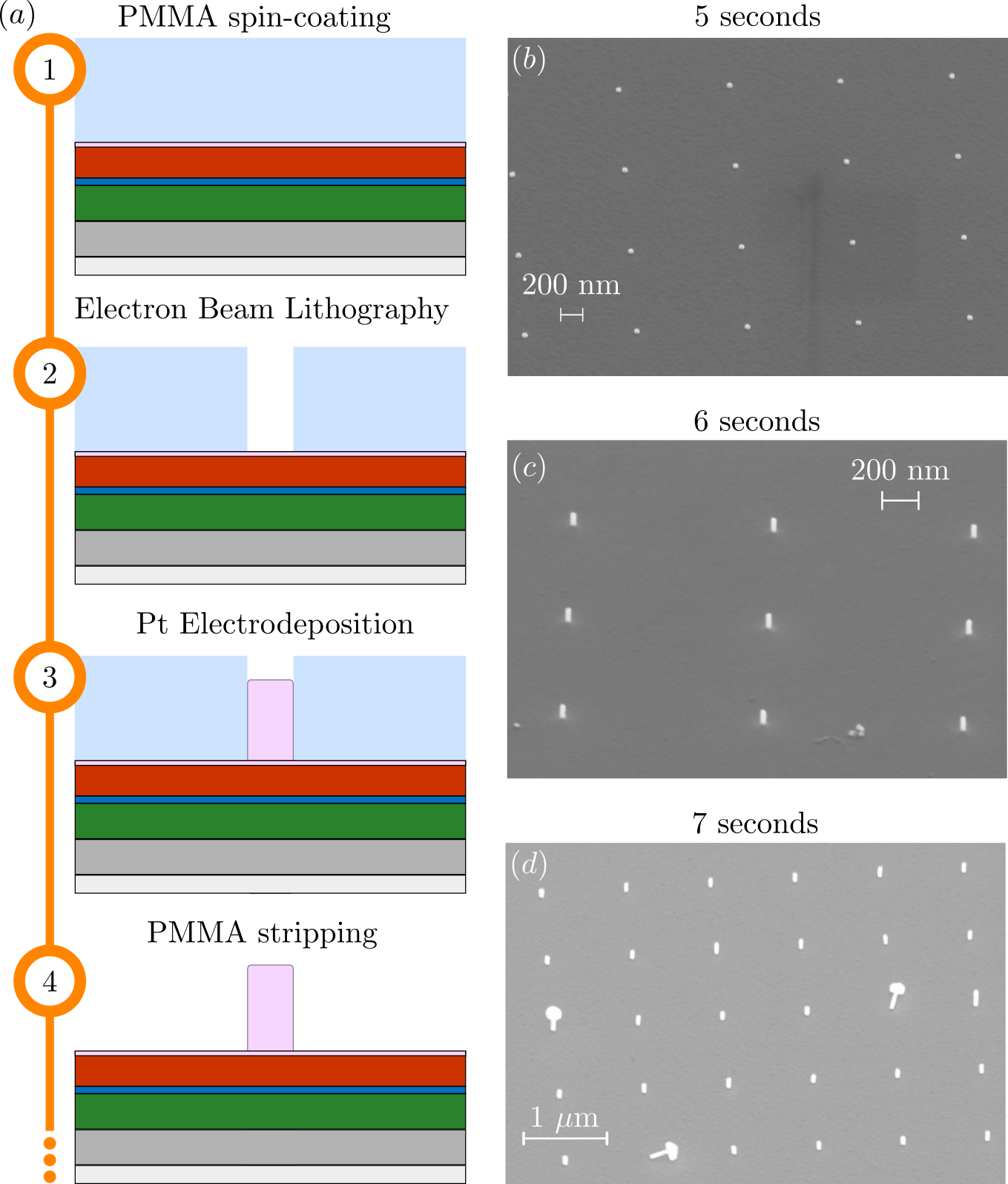}
  \caption{($a$) Process flow to integrate electrodeposition on to the MTJ and scanning electron microscopy of pillar arrays for a nominal EBL diameter of \SI{32}{\nano\meter} after PMMA stripping, for (\textit{b}) 5, (\textit{c}) 6 and (\textit{d}) \SI{7}{\second} electrodeposition after a \SI{10}{\second} OCP step}.
  \label{figure:figure4}
\end{figure}

Figure \ref{figure:figure4} ($a$) shows the process flow of the proposed approach: (1) PMMA is spin-coated with a specific thickness, (2) the patterns are done by electron-beam lithography, (3) Pt is electrodeposited for a certain duration at the deposition potential and (4) the PMMA is removed, leaving pillars on the MTJ stack. The latter is done through a combination of an overnight acetone bath, followed by a light water rinse, avoiding ultrasound. For both the Ta | Au bilayer and the unpatterned MTJ stack, we use a potential of \SI{-0.55}{\volt}. For the latter, the contact is made through the wafer edge, where PMMA is physically removed , providing a lateral contact path through the continuous Pt capping layer to the nano-via opening.

Figure \ref{figure:figure4} shows scanning electron microscope images, after PMMA removal, for ($b$) 5, ($c$) 6 and  ($d$) \SI{7}{\second} electrodeposition at a potential of \SI{-0.55}{\volt} after a \SI{10}{\second} OCP on arrays defined by EBL with a CD of \SI{32}{\nano\meter}. For the case of a \SI{5}{\second} electrodeposition, the deposit is very thin, which can be associated with the onset of the growth.
\begin{figure*}[!t]
\centering
  \includegraphics[scale = 1]{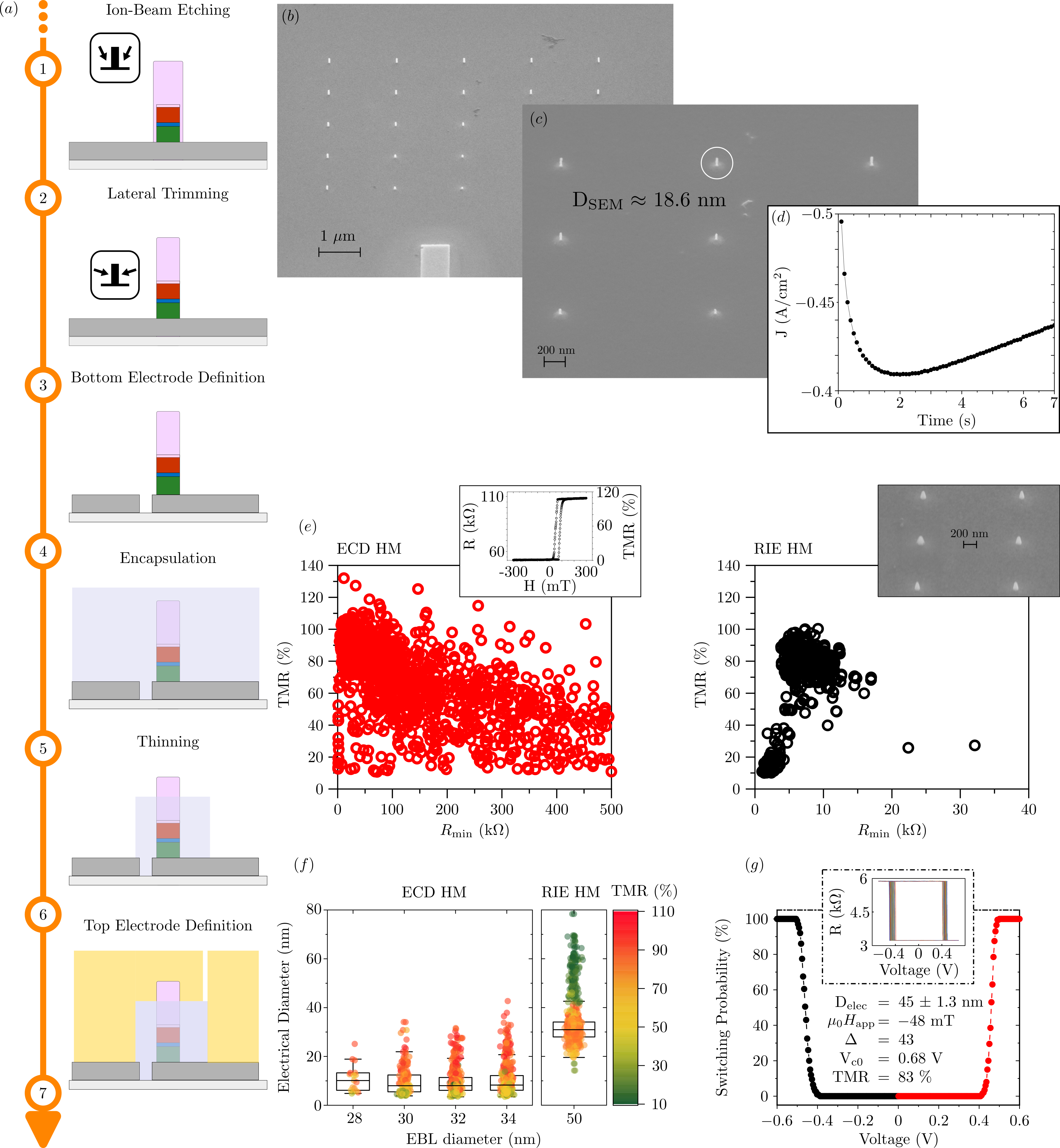}
  \caption{($a$) Process-flow for the fabrication and electrical measurement of the direct integration of electrodeposition with a magnetic tunnel junctions after PMMA removal. Scanning electron microscopy images for a pillar array with electron-beam lithography nominal CD of \SI{32}{\nano\meter} after ($b$) PMMA removal and ($c$) after ion-beam etching and lateral trimming. ($d$) Density of cathodic current as a function of time after a \SI{10}{\second} OCP step}. (\textit{e}) Dependence of the TMR on the $R_\textrm{min}$ for (\textit{left side}) the electrodeposition process (with an individual resistance $\times$ field measurement) and (\textit{right side}) the conventional RIE hard-mask process (with inset showing a scanning electron microscopy images after \SI{12}{\minute} lateral trimming). (\textit{f}) Dispersion of the estimated electrical diameter for the conventional and electrodeposition integration process for different nominal diameters and (\textit{g}) switching probability versus pulse voltage (calculated from the quasi static measurements in the inset) for a device from the electrodeposition integration process.
  \label{figure:figure5}
\end{figure*}
For \SI{6}{\second} electrodeposition, we observe a good filling of the nano-vias, with narrow and straight pillars. For the case of \SI{7}{\second}, from the mushroom shape, it appears that some of the structures suffered overgrowth. In this situation, the straight pillars have a thickness close to that of the spin-coated PMMA. Although the structures electrodeposited for \SI{6}{\second} show a higher yield, we considered the \SI{7}{\second} the best for the electrical contact. This is because, in the subsequent process flow, we need a thick pillar to connect to the top electrode. Different MTJ processes could very well use thinner deposits, which promotes a larger yield and smaller device-device dispersion. We then proceed with the electrodeposition in electron-beam-defined nano-vias of 28, 30, 32 and \SI{34}{\nano\meter} on a 2 inch wafer.

The fabrication of the devices follows the process flow presented in Figure \ref{figure:figure5} (\textit{a}). After PMMA removal (shown in Figure \ref{figure:figure5} (\textit{b})), the stack is etched at \SI{55}{\degree}(relative to the plane normal) using ion beam etching until the buffer is reached (1). At this point, since there can be some redeposition of Pt and other materials around the sidewalls of the pillar, we do a lateral trimming for \SI{1}{\minute} at a grazing angle of \SI{10}{\degree} (2). From Figure \ref{figure:figure5} (\textit{c}) we see that after this light cleaning, we are left with pillars with a lateral dimension below \SI{20}{\nano\meter}. The different pillar height can be understood through the measured density of cathodic current (assuming the total patterned area from electron-beam lithography) as a function of time [Figure \ref{figure:figure5} (\textit{d})], after a \SI{10}{\second} OCP. We see that, after \SI{2}{\second}, there is an increase in the measured density of current, which is consistent with a larger contact area. This hints that there might be a non-uniform growth, leading to a different pillar thickness along the wafer. Afterwards, the bottom electrode is defined by etching the buffer layer (3) and the pillar is encapsulated (4). After thinning this encapsulation to uncover the conductive electrodeposited Pt (5), we deposit the top electrode (6) that allow for further electrical contact (7). The resistance is measured while sweeping a perpendicular magnetic field in the range of  [-- 300, \SI{300}{\milli\tesla}]. These allow to trace hysteresis loops as the one shown in the inset of the left Figure \ref{figure:figure5} (\textit{e}). The minimum resistance state associated with the parallel magnetisation state $R_\textbf{min}$, and associated TMR, are shown in Figure \ref{figure:figure5} (\textit{e}) for (left) the process flow involving the electrodeposited Pt (ECD HM) and (right) for a reference, conventional RIE hard-mask process flow (RIE HM), with identical MTJ stack. In both situations, the presented devices have a $R_\textrm{min} > \SI{1}{\kilo\ohm}$, $\textrm{TMR}>\SI{10}{\percent}$ and a coercivity and stray field (resulting from an uncompensated reference layer, seen as a shift around 0 mT of the example RH loop shown in the inset of the figure) above \SI{1}{\milli\tesla}. We note that there is a broad distribution of $R_\textrm{min}$ for the case of electrodeposition when compared with the usual hard-mask process. Considering a circular junction and that the $R \cdot A$ product of the tunnel barrier is the same in both flows, the device associated electrical diameter ($D_\textrm{elec}$) can be calculated through $R_\textrm{min}$ as $D_\textrm{elec} = \sqrt{[4(R\cdot A)]/[\pi R_\textrm{min}]}$, which assuming it is maintained constant after device fabrication indicates that, for this specific situation, the larger $R_\textrm{min}$ can be associated to smaller diameters. Usually, this electrical diameter is smaller than the one measured by SEM because of oxidation, intermixing and possible damage to the sidewalls of the MTJ \cite{kobayashi_sigmoidal_2021, almeida_quantitative_2022}. Moreover, we observe two different trends for the different processes. For the case of electrodeposition, we see that the TMR decreases as $R_\textrm{min}$ increases. This is commonly associated to a parallel resistance that becomes more important as the resistance of the device increases, usually coming from redeposition in, our case Pt. On the other hand, for the conventional process, we see a decrease of TMR as the resistance of the device decreases. This behaviour is usually associated to a contact resistance. This type of contact resistance is usually not detrimental. However in these devices, as we can see from the scanning electron images shown in the inset of Figure \ref{figure:figure5} (\textit{e}), the pillar shape is pyramidal. This may lead to a large contact resistance with the top electrode, possibly due to the extreme trimming (of \SI{12}{\minute}) necessary to reach such small dimensions. This extreme trimming can also damage significantly the sidewalls of the tunnel barrier, leading to intermixing and possibly reducing TMR. Additional studies are necessary to assess the possible reduction in maximum TMR because of the aggressive trimming. The electrodeposition process also has a contact resistance, and the conventional process a parallel resistance (related to some sidewall redeposition), although a much smaller contribution in the overall trend. Figure \ref{figure:figure5} (\textit{f}) shows the comparison of the dispersion in electrical diameter for the conventional process (for a nominal EBL diameter of \SI{50}{\nano\meter}) and for the electrodeposition process. We observe that we can reach electrical diameters below \SI{10}{\nano\meter} using the electrodeposition process, while maintaining a TMR above \SI{100}{\percent}. The number of surviving devices for the electrodeposition process increases as the nominal EBL diameter increases, with a yield (related to the number of nano-vias defined by EB) of \SI{11}{\percent} for \SI{28}{\nano\meter}, \SI{26}{\percent} for \SI{30}{\nano\meter} and \SI{65}{\percent} for 32 and \SI{34}{\nano\meter}. We believe that there are several factors that can impact this yield. Firstly, for the smallest nano-via lateral dimension, the development of the PMMA might still leave some residues that don't allow nucleation. This can result in a smaller hard-mask thickness that won't connect to the top electrode, leading to open devices. Additionally, because of the very large aspect-ratio (thickness of \SI{220}{\nano\meter} with diameters of \SI{28}{\nano\meter}), some of the pillars might fall. Similar to the already discussed possibility of overgrowth, most of these constraints come from our specific process flow and are not considered a limitation for future integrations. The removal of PMMA from the bottom of the hole, at this stage, is expected to be the biggest liability. Optimisation of the development conditions or the use of a different electron-beam resist can be options to overcome this limitation. It should be noted that, because of the different starting nominal diameter, no direct device-device comparison between the two processes is made.

To further confirm that electrodeposition does not affect the transport properties of the magnetic tunnel junction, we switch magnetisation of the storage layer using spin-transfer torque. This is done by sweeping the voltage from negative to positive values using \SI{100}{\nano\second} voltage pulses 200 times. A field of \SI{-48}{\milli\tesla} is applied throughout the measurement to compensate for the stray field originating from the reference layer. After each voltage pulse, the resulting resistance is measured using a small DC voltage of \SI{30}{\milli\volt}. The probability of having a full switching from antiparallel -- parallel and parallel -- antiparallel is shown in Figure \ref{figure:figure5} (\textit{g}) (the distributions of resistance -- voltage after each pulsed voltage event are shown in the inset of the figure); from the fitting of the switching probability we can further obtain the critical switching voltage ($V_\textrm{c0}$) and the associated thermal stability factor ($\Delta$). This measurement is done for a device with smaller resistance (larger diameter), as the very small devices show a superparamagnetic behaviour because of their smaller dimension.

\section{Conclusions and Prospects}
Using Pt electrodeposition as a proof of concept, we have demonstrated that and electrochemical step can be directly integrated into the fabrication of a functional perpendicular MTJ. We fabricated pillars by filling EBL defined nano-vias and used them as the metallic hard-mask. Some of the fabricated devices exhibit TMR above \SI{100}{\percent} and electrical diameters of less than \SI{10}{\nano\meter}. We demonstrated STT switching in a larger device. The present process still exhibits limitations in yield and device-device dispersion, particularly for the smallest CD. We expect that further optimisation of resist development, nano-via cleaning and electrodeposition uniformity should improve reproducibility. Beyond this specific implementation, this approach might offer a route to incorporate electrodeposited magnetic and/or non-magnetic layers into laterally confined structures, including architectures that could be difficult to define through blanket film deposition or conventional patterning \cite{n_cacoilo_dipole-coupled_2024}. This technique could be suitable for concepts that use storage layers with a large aspect ratio \cite{watanabe_shape_2018, perrissin_highly_2018}, magnetic hard masks \cite{garello_manufacturable_2019} and magnetic/non-magnetic multilayers, such as Co/Pt \cite{jyoko_preparation_1999, jyoko_characterization_2000}, that may exhibit magnetocrystalline anisotropy under certain electrolyte conditions \cite{georgescu_microstructural_2000, pattanaik_electrodeposition_2007}. Such approaches could increase the range of materials and geometries available for spintronic nano-devices and help bridge the gap between electrically tunable devices and emerging concepts in 3D magnetism. The demonstration of the active role of electrodeposited materials within the MTJ stack remains an important objective for future work. 

\section*{Supplementary information}
\subsection*{Optimisation of the PMMA thickness}
\begin{figure}[h!]
\centering
  \includegraphics[scale = 1]{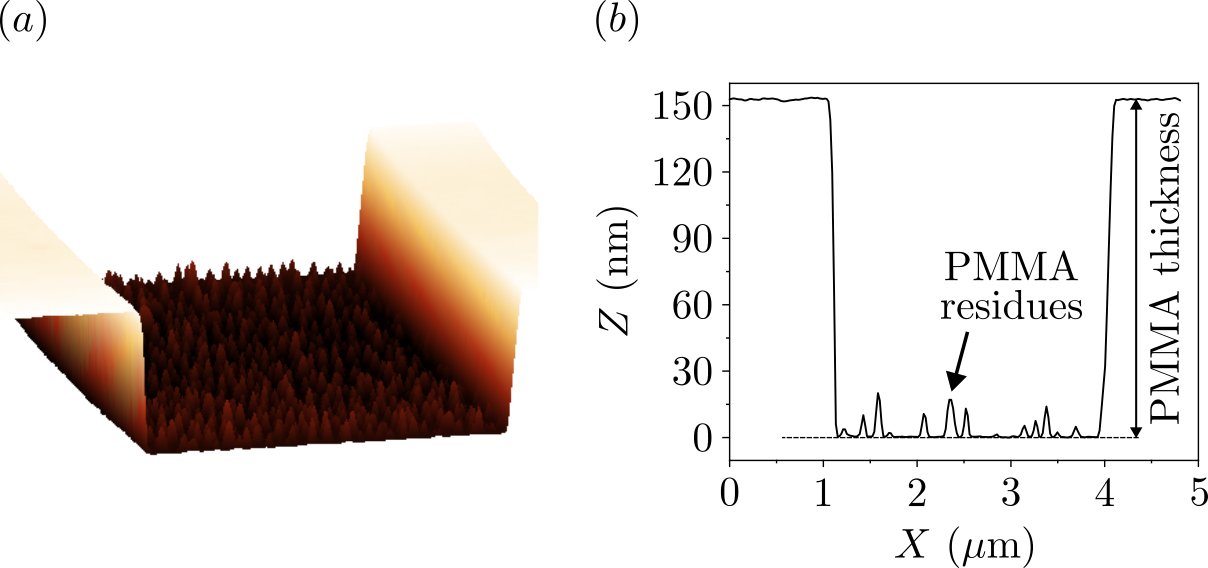}
  \caption{(\textit{a}) 3D topography profile of a trench formed by electron beam-lithography in PMMA and (\textit{b}) associated depth profile for a PMMA spin-coating of 1000 rpm. Data retrieved from atomic force microscopy measurements.}
  \label{figure:figure6}
\end{figure}

For our conventional nanofabrication process flow, PMMA is spin-coated at 4000 rpm and baked at \SI{180}{\degreeCelsius} for 5 minutes, which gives it a thickness of around \SI{70}{\nano\meter}. Although it is enough for the usual hard-mask process, it is not thick enough for the integration with electrodeposition. To increase it, we can simply modify the spin-coating conditions, such as reducing the rotations per minute (rpm). The thickness of the PMMA is then measured, after development, in trenches defined in the electron-beam lithography mask using an atomic force microscope (AFM). An example of the height profile is shown in Figure \ref{figure:figure6}, for the case of spin-coated PMMA at 1000 rpm. In addition to the increase in thickness, there are also some remaining PMMA residues at the bottom of the trench. Although not detrimental to our measurements, it hints at a possible obstacle during nucleation since the bottom of some of the nano-vias might not be completely clean. This can reduce the nanofabrication yield and impact the shape of the electrodeposited material (as discussed during the paper). 

Although a thickness of \SI{150}{\nano\meter} can be reached with a single PMMA deposition, since the electrochemical deposition rate can become unstable and difficult to control, it is safer to increase the thickness further, allowing a wider range of thicknesses inside the nano-vias. For this purpose, we use a double-baking approach, in which a first layer of PMMA is spin-coated (the thicker portion) and baked at \SI{180}{\degreeCelsius}. Although usually done for \SI{5}{\minute}, we restricted ourselves to \SI{1}{\minute} in this first step, allowing for polymerization and a solid interface for the following PMMA spin-coating. We then spin-coat a second thinner PMMA and proceed with the usual \SI{5}{\minute} baking. This is done so that the parameters of the electron beam writing are similar in both layers. The different thickness values of PMMA are shown for the different rpms used for a single and double deposition (extracted by atomic force microscopy) in table \ref{table}.

\begin{table}[h!]
\centering
\caption{Thickness of the resulting 2$\%$ PMMA under different spin-coating conditions.}
\begin{tabular}{lcccccc}
\multicolumn{1}{c}{} & \multicolumn{6}{c}{} \\
rpm$_1$                 & 1000  & 2000  & 4000 & 4000 & 2000 & 1000 \\
rpm$_2$                 & ---   & ---   & ---  & 4000 & 4000 & 4000 \\
$t_\textrm{PMMA}$ (nm)  & 150   & 100    & 70  & 140  & 170  & 220 
\end{tabular}
\label{table}
\end{table}

\section*{Author contributions}
\textbf{Nuno Caçoilo:} Conceptualization (equal); Methodology (lead); Investigation (lead); Formal analysis (lead); Validation (equal); Data curation (lead); Visualization (lead); Project administration (lead); Writing -- original draft (lead); Writing -- review and editing (equal). \textbf{Laurent Cagnon:} Conceptualization (equal); Methodology (supporting); Investigation (supporting); Formal analysis (supporting); Validation (equal); Resources (equal); Writing -- review and editing (equal). \textbf{Ricardo Sousa:} Conceptualization (supporting); Methodology (supporting); Resources (equal). \textbf{Olivier Fruchart:} Conceptualization (equal); Methodology (supporting); Validation (equal); Supervision (equal); Funding acquisition (equal); Writing -- review and editing (equal). \textbf{Ioan-Lucian Prejbeanu:} Conceptualization (equal); Methodology (supporting); Validation (equal); Supervision (equal); Funding acquisition (equal); Writing -- review and editing (equal).

\section*{Conflicts of interest}

There are no conflicts to declare.

\section*{Data availability}
All data supporting the findings of this study are available in this article and the supplementary information (SI) or are available from the corresponding author upon request.

\section*{Acknowledgements}
The authors would like to thank S. Lequeux and N. Boscolo Meneguolo for fruitful discussions and the Materials and Nanofabrication support teams of SPINTEC for their valuable assistance. This work was partly supported by ERC Advanced Grant MAGICAL NO. 669204, ANR-bed-RAM (ANR-23-CE24-0016) and the French RENATECH network, implemented at the Upstream Technological Platform in Grenoble PTA (ANR-22-PEEL-0015). N. Caçoilo acknowledges financial support from the CFR thesis from CEA.

\balance

\renewcommand\refname{References}
\bibliography{ReducedBib} 
\bibliographystyle{rsc} 

\newpage
\end{document}